\documentclass[prd,nofootinbib,twocolumn,superscriptaddress,preprintnumbers,balancelastpage,nofootinbib,aps]{revtex4-2}

\usepackage{graphicx}  
\usepackage{dcolumn}   
\usepackage{bm}        
\usepackage{amssymb,amsmath}
\usepackage{array}
\usepackage{slashed}   
\usepackage{xcolor}
\usepackage[normalem]{ulem}
\usepackage{multirow}
\usepackage{tabularx}
\usepackage{booktabs} 
\usepackage{multirow}
\renewcommand{\eqref}[1]{Eq.~(\ref{#1})}

\usepackage{dsfont}
\usepackage{comment}
\usepackage{physics}
\usepackage{soul}
\usepackage[caption=false]{subfig}

\usepackage[dvipsnames,svgnames,table]{xcolor}
\usepackage{silence}
\usepackage{capt-of}
\usepackage[colorlinks=true,allcolors=black]{hyperref}

\graphicspath{{./}{../}{body/}{../body/}{images/}{../images/}}

\def\be{\begin{equation}}
\def\ee{\end{equation}}
\def\bea{\begin{eqnarray}}
\def\eea{\end{eqnarray}}

\hypersetup{
    colorlinks=true,
    urlcolor=blue,
    linkcolor=blue,
    citecolor=blue
}

\newcommand{\Mpc}{h/\text{Mpc}}

\definecolor{cborange}{HTML}{e69f00}
\definecolor{cbgreen}{HTML}{009e73}
\definecolor{cbyellow}{HTML}{f1dd42}
\definecolor{cblblue}{HTML}{56b4e9}
\definecolor{cbblue}{HTML}{0000FF}
\definecolor{defgrey}{HTML}{808080}
\definecolor{defgreen}{HTML}{008000}
\definecolor{defred}{HTML}{FA5F55}

\def\beq{\begin{equation}}
\def\eeq{\end{equation}}

\def\be{\begin{eqnarray}}
\def\ee{\end{eqnarray}}

\begin{document}
\widetext

\title{A reanalysis of DESI Data Release 1 power spectra}
\author{Francesco Verdiani}\email{francesco.verdiani@tum.de}
\affiliation{Physik Department T31, Technische Universit\"at M\"unchen, James-Franck-Str.\ 1, D-85748 Garching, Germany}
\affiliation{SISSA - International School for Advanced Studies, Via Bonomea 265, 34136 Trieste, Italy}

\author{Pierre Zhang}\email{pierre.zhang@unimi.it}
\author{Emanuele Castorina}\email{emanuele.castorina@unimi.it}
\affiliation{Dipartimento di Fisica “Aldo Pontremoli”, Universit\`a degli Studi di Milano and \\INFN, Sezione di Milano,
Via Celoria 16, 20133 Milan, Italy}

\begin{abstract}
In light of the recent discrepancies between measurements from the Dark Energy Spectroscopic Instrument (DESI) and Cosmic Microwave Background data from the \textit{Planck} satellite within the standard $\Lambda$CDM model, we reanalyse the galaxy power spectra from DESI first data release (DR1), looking for clues as to which part of the measurements drive most of the tension. We perform a blind search for the combination of data points that maximises
the difference between the measured data vector and a reference template, 
taken either to be the mean measurements from a DESI mock galaxy catalog or an analytical best-fit model with cosmological parameters fixed to \textit{Planck} preferred values. 
Our search identifies a localised, isotropic along the line-of-sight, excess of power around $k \sim 0.12\, h/{\rm Mpc}$ over either reference template, concentrated in the three DESI lowest redshift bins and in the North Galactic Cap (NGC). 
Accounting for look-elsewhere effects, the excess tension with \textit{Planck} is about $3\sigma$, and reduces roughly to $2\sigma$ when allowing the $\Lambda$CDM cosmological parameters to vary.
While we find no decisive evidence for a dependence on target selection, the three lowest-redshift bins in the NGC DECaLS region, where the excess is highly significant, yield constraints on $\Omega_m$ and $H_0$ that are in 2.5$\sigma$ tension with the rest of DESI DR1 data, which are otherwise compatible with \emph{Planck}.
\end{abstract}

\maketitle

\section{Introduction and main results}
The fourth generation of wide Large Scale Structure (LSS) surveys, such as DESI \cite{DESI:2025fxa}, Euclid \cite{Euclid:2024yrr}, SPHEREx \cite{SPHEREx:2014bgr}, the Rubin Observatory \cite{LSSTDarkEnergyScience:2012kar} and the Roman telescope \cite{Wang:2021oec}, is currently mapping the low-redshift Universe with unprecedent precision, with the hope of shedding light on the nature of Dark Matter (DM) and Dark Energy (DE). Over the last few years, DESI has presented its first measurements of background cosmological distances via Baryon Acoustic Oscillations (BAO) and of cosmological parameters from fitting the full shape of the galaxy power spectra \cite{DESI:2024mwx,DESI:2024jxi,DESI:2025zpo,DESI:2025zpo,DESI:2025zgx,DESI:2024hhd}. These data revealed a tension between the cosmological model preferred by the low-redshift Universe and a $\Lambda$CDM model based on Cosmic Microwave Background data at high redshift and then extrapolated to late times. In particular, DESI data prefer a lower value of the DM density $\omega_m$ compared to the one inferred by the analysis of \textit{Planck}, ACT and SPT data \cite{Planck:2018vyg,AtacamaCosmologyTelescope:2025blo,SPT-3G:2025bzu}. This discrepancy, roughly at the 2$\sigma$ level depending on the precise data combination, has attracted widespread attention owing to the several extensions of the standard cosmological model that could explain it, see \emph{e.g.} Refs.~\cite{DESI:2024kob,DESI:2025fii,Bottaro:2024pcb,Clini:2026kdj,Lu:2025gki,Chen:2025mlf,Goldstein:2025epp,Garny:2025szk,Bedroya:2025fwh,DESI:2025wyn,Li:2026xaz,Liu:2025bss,Sailer:2025lxj,Gomez-Valent:2026ept} to cite just a few. 

While these results are based on global fits to DESI data, they still leave open the question of which part of the dataset is driving the tension with CMB experiments. The main goal of this work is to identify the range of redshifts and scales most responsible for the DESI preference of a lower value of $\omega_m$, by reanalysing the publicly available DESI Data Release 1 (DR1) data \cite{DESI:2025fxa}. 
Our methods look for patterns of excess or deficit of power between the power spectrum measurements and a reference template based on either mock catalogs or a theoretical model. Searching for a pattern without knowing beforehand where it is located comes with a so-called look-elsewhere effect (LEE), especially in a huge dataset like DESI, but this penalty can be nowadays carefully taken into account~\cite{Bayer:2020pva,Bayer:2026syv}. 

\begin{figure*}
    \centering
    \includegraphics[width=\textwidth]{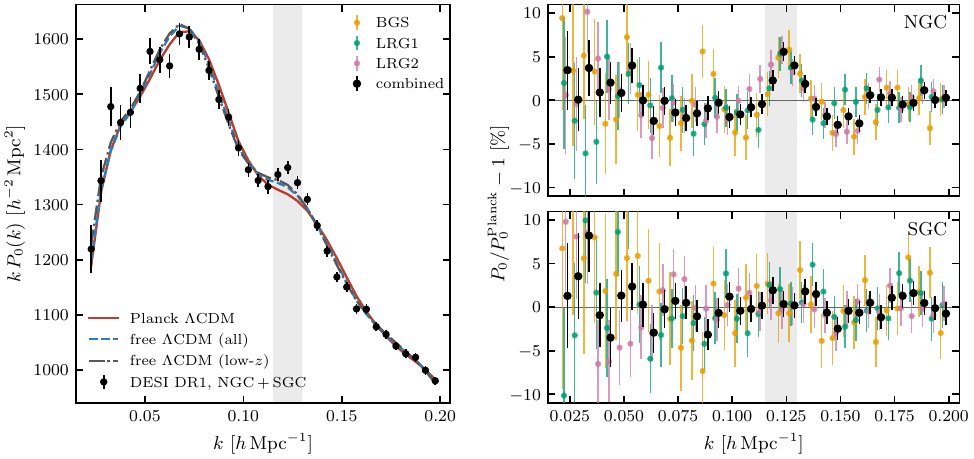}
    \caption{\emph{Left panel:} The measured NGC+SGC power spectrum monopole combined as in \eqref{eq:comb}, over the three low-$z$ redshift tracers (black points with errorbars).  $\Lambda$CDM EFTofLSS best-fit references are shown for comparison: \textit{Planck} cosmology (red), the best fit to all DESI tracers (dashed blue), and the best fit to only BGS, LRG1, and LRG2 (dot-dashed grey). \emph{Right panel:} Relative difference between the measurements and the \textit{Planck} best fit, in NGC (upper panel) and SGC (lower panel). Different colors show the individual low-$z$ tracers, while black points display the combined measurements.\label{fig:DR1data}}
\end{figure*}

Our main results can be summarised as follows. Compared to either mock catalogs with a fiducial \textit{Planck} cosmology or to a theoretical best-fit template based on the Effective Field Theory (EFT) of LSS \cite{Carrasco:2012cv,Baumann:2010tm},  also assuming \textit{Planck} cosmology, the three low redshift bins of DESI DR1 show an excess of power in the range of scales between $k\sim 0.11\text{-}0.13\,\Mpc$ with a  global significance, \emph{i.e.} accounting for LEE, of roughly 4$\sigma$ and 3$\sigma$, respectively. The set of data points can be easily identified in Fig.~\ref{fig:DR1data} where we show the combined power spectrum monopole of the three low$-z$ samples against a \textit{Planck} $\Lambda$CDM best fit. This excess is present only in one patch of the sky, the North Galactic Cap (NGC) and it is absent in the South Galactic Cap (SGC). It also looks isotropic, in the sense that higher multipoles of the power spectrum show a much lower preference for an excess, if anything at all. Especially this last result suggests, together with the fact that the excess appears at the same comoving scales across redshifts and is confined to low-$z$ tracers, that our finding cannot be easily interpreted as a systematic effect, which are typically angular, \emph{i.e.} in the plane of the sky and coming for example from the target selection, or radial, \emph{e.g.} due to the redshift distribution. 

Furthermore, if we replace the reference \textit{Planck} best-fit model with a $\Lambda$CDM fit to the full DESI dataset comprising six tracers, the significance of the excess is reduced at around 3$\sigma$ in NGC, and below 2$\sigma$, again in NGC, if we restrict the fit to the three low-$z$ samples. This implies that this excess of power can be partially fitted out within the standard cosmological model. 
However, in the absence of a physical motivation for assigning different cosmologies to different sky regions, these findings should be interpreted as diagnostic rather than explanatory. Hence, barring a more complex explanation, at face value the tension between DESI and CMB data could be due to a large and unusual fluctuation in NGC of approximately 4$\sigma$ under the $\Lambda$CDM hypothesis. 

The remainder of this work is organised as follows. Section~\ref{sec:data} describes the DESI DR1 datasets with the accompanying sets of mock catalogs, and defines the statistical methods employed in this paper.
Section~\ref{sec:results} presents our main findings for various combinations of data, reference templates and statistical estimators, while Section~\ref{sec:outlook} summarises our work and discusses some future directions. 
Complementary materials and analyses are provided in appendices. 

\begin{table*}
\centering
\small
\setlength{\tabcolsep}{4pt}
\begin{tabular}{llccccccc}
\toprule
  & Reference & $Z$ global & $Z$ local & mocks $\geq$ data & $Z_3$ & $\chi^2$ ($\sigma$) & sliding $\chi^2$ & sliding $\Delta\chi^2$ \\
  & & [$\sigma$] & [$\sigma$] & & [$\sigma$, local] & & [$\sigma$, global] & [$\sigma$, global] \\
\midrule
  \multicolumn{9}{l}{\textbf{NGC\,+\,SGC}} \\
  & EZmocks & $4.4\,/\,4.0$ & $5.3\,/\,4.9$ & $0\,/\,0$ & $5.3\,/\,4.8$ & $99.7\,/\,85.0$ ($5.4\,/\,4.5$) & $4.4\,/\,4.0$ & $4.9\,/\,4.2$ \\
  & Abacus & $3.6\,/\,3.3$ & $4.6\,/\,4.4$ & $0\,/\,0$ & $4.5\,/\,4.3$ & $74.2\,/\,61.4$ ($3.7\,/\,2.8$) & $3.6\,/\,3.4$ & $3.4\,/\,2.9$ \\
  & Planck $\Lambda$CDM & $3.2\,/\,2.8$ & $4.3\,/\,3.9$ & $2\,/\,3$ & $4.1\,/\,3.7$ & $77.5\,/\,64.0$ ($4.0\,/\,3.0$) & $3.2\,/\,2.8$ & $3.1\,/\,2.5$ \\
  & Free $\Lambda$CDM (all) & $1.7\,/\,1.4$ & $3.2\,/\,2.9$ & $69\,/\,161$ & $2.8\,/\,2.5$ & $56.9\,/\,46.9$ ($2.4\,/\,1.6$) & $1.8\,/\,1.4$ & $1.6\,/\,1.0$ \\
  & Free $\Lambda$CDM (low-$z$) & $1.2\,/\,0.9$ & $2.8\,/\,2.6$ & $224\,/\,345$ & $2.4\,/\,2.2$ & $52.7\,/\,43.4$ ($2.1\,/\,1.3$) & $1.2\,/\,0.9$ & $1.5\,/\,1.0$ \\
  \midrule
  \multicolumn{9}{l}{\textbf{NGC}} \\
  & EZmocks & $4.6\,/\,4.0$ & $5.4\,/\,5.0$ & $0\,/\,0$ & $4.9\,/\,4.4$ & $90.0\,/\,76.6$ ($4.8\,/\,3.9$) & $4.7\,/\,4.0$ & $4.4\,/\,3.8$ \\
  & Abacus & $3.6\,/\,3.3$ & $4.6\,/\,4.4$ & $0\,/\,1$ & $4.1\,/\,3.9$ & $77.7\,/\,64.1$ ($4.0\,/\,3.0$) & $3.8\,/\,3.3$ & $3.2\,/\,2.6$ \\
  & Planck $\Lambda$CDM & $4.2\,/\,3.8$ & $5.2\,/\,4.7$ & $0\,/\,0$ & $4.6\,/\,4.2$ & $74.5\,/\,62.1$ ($3.8\,/\,2.8$) & $4.3\,/\,3.8$ & $3.9\,/\,3.2$ \\
  & Free $\Lambda$CDM (all) & $3.1\,/\,2.7$ & $4.2\,/\,3.9$ & $2\,/\,6$ & $3.5\,/\,3.2$ & $58.3\,/\,48.4$ ($2.6\,/\,1.7$) & $3.1\,/\,2.7$ & $2.5\,/\,1.9$ \\
  & Free $\Lambda$CDM (low-$z$) & $2.3\,/\,2.0$ & $3.6\,/\,3.3$ & $18\,/\,51$ & $2.8\,/\,2.6$ & $53.1\,/\,43.9$ ($2.1\,/\,1.4$) & $2.4\,/\,2.0$ & $1.7\,/\,1.2$ \\
  \midrule
  \multicolumn{9}{l}{\textbf{SGC}} \\
  & EZmocks & $1.8\,/\,1.4$ & $3.2\,/\,2.9$ & $73\,/\,137$ & $2.2\,/\,2.1$ & $51.7\,/\,42.7$ ($2.0\,/\,1.3$) & $1.4\,/\,1.0$ & $1.8\,/\,1.3$ \\
  & Abacus & $1.0\,/\,0.9$ & $2.6\,/\,2.6$ & $300\,/\,359$ & $2.0\,/\,2.0$ & $35.4\,/\,29.4$ ($0.7\,/\,0.3$) & $0.3\,/\,0.2$ & $0.3\,/\,0.1$ \\
  & Planck $\Lambda$CDM & $0.2\,/\,0.1$ & $2.0\,/\,1.9$ & $827\,/\,887$ & $0.7\,/\,0.7$ & $30.4\,/\,24.5$ ($0.3\,/\,0.1$) & $0.2\,/\,0.1$ & $0.3\,/\,0.2$ \\
  & Free $\Lambda$CDM (all) & $0.3\,/\,0.2$ & $2.1\,/\,1.9$ & $772\,/\,859$ & $-0.0\,/\,0.0$ & $27.6\,/\,22.3$ ($0.2\,/\,0.0$) & $0.3\,/\,0.2$ & $0.3\,/\,0.2$ \\
  & Free $\Lambda$CDM (low-$z$) & $0.0\,/\,0.0$ & $1.7\,/\,1.6$ & $966\,/\,989$ & $0.2\,/\,0.2$ & $27.2\,/\,21.9$ ($0.2\,/\,0.0$) & $0.1\,/\,0.0$ & $0.2\,/\,0.1$ \\
\bottomrule
\end{tabular}
\caption{Largest excess significance in the DESI DR1 combined low-$z$ tracer (BGS, LRG1, LRG2) power-spectrum monopoles. 
All global statistics, estimated blindly, are found maximal for the  excess featured in Fig.~\ref{fig:DR1data} at  $k \sim 0.12 \, \Mpc$.
Corresponding local statistics are then estimated for that selected pattern, with differences in the significance driven by LEE. 
Each entry gives the value for the plain / inflated EZmock covariance (variance $\times1.39$ for BGS, $\times1.15$ for LRG). 
$Z$ local: largest excess $|Z_{j,w}|$ over combinations of $w=1$--$5$ consecutive points starting from bin $j$; $Z$ global: the same after the look-elsewhere correction; Mocks $\geq$ data: EZmocks whose $Z$ reaches or exceeds the data's; $Z_3$: signed significance of the sum over the three bins  $k = 0.1175$--$0.1275\,\Mpc$; $\chi^2$ over the 36 bins and its significance; Sliding $\chi^2$ and $\Delta\chi^2$: best window of widths 1--5, global significance.}
\label{tab:bump_main}
\end{table*}
\section{Data and methodology}
\label{sec:data}
\subsection{The DESI DR1 data and mock catalogs}
\label{sec:DR1}

\paragraph{Power spectra} In this work we analyse the public DESI DR1 data, divided in twelve samples, two per galactic cap (GC), north (NGC) and south (SGC), across six redshift bins: Bright Galaxy Sample (BGS), Luminous Red Galaxies 1 (LRG1), Luminous Red Galaxies 2 (LRG2), Luminous Red Galaxies 3 (LRG3), Emission line Galaxies 2 (ELG2), and Quasars (QSO). These samples have an effective redshift ranging from $z_{\rm BGS} = 0.295$ to $z_{\rm QSO} = 1.491$, and NGC spans roughly $50\%$ more area of the sky than SGC. For a discussion about the construction of the DESI DR1 LSS catalogs, we refer the reader to Refs.~\cite{DESI:2024aax,DESI:2022nlo,DESI:2023mkx,Ross:2024nlf}. 
When available, for each sample we use official DESI products consisting in individual power spectrum measurements from DR1 data and mocks, and their corresponding window function matrices.\footnote{Publicly available at \url{https://data.desi.lbl.gov/public/dr1/vac/dr1/full-shape-bao-clustering/v1.0/data}. We have remeasured these data independently finding negligible differences. } 
For the additional samples considered in this work, we follow the DESI official pipeline, measuring the power spectra and survey mask functions using DESI official estimator code \texttt{pypower}\footnote{\url{https://github.com/cosmodesi/pypower}} \cite{DESI:2024aax}, based on \texttt{nbodykit}~\cite{Hand:2017pqn,Hand:2017irw}.  
Our analysis covers the range of scales $0.02\leq k / (\Mpc)<0.2$, with a total of 36 bins per power spectrum multipoles, namely the monopole $P_0(k)$ and the quadrupole $P_2(k)$.

\paragraph{Mocks and covariance} Two sets of DESI DR1 mocks have been released. The EZmocks are a large set of simulated catalogs \cite{Forero-Sanchez:2024bjh}, with 1000 realisations per tracer and per GC, where the DM dynamics is followed approximately, onto which galaxies are painted according to an effective bias model \cite{Chuang:2014vfa,eBOSS:2020wwo}. Their primary use is to estimate the covariance of the power spectra. 
DESI also provides 25 Abacus mocks \cite{DESI:2024zvr}, based on high-fidelity $N$-body simulations \cite{Garrison:2021lfa,Maksimova:2021ynf}, where galaxies are populated using a Halo Occupation Distribution (HOD) \cite{Scoccimarro:2000gm} model to match the DESI measurements. Both sets of simulated catalogs are based on a \textit{Planck} preferred $\Lambda$CDM cosmological model~\cite{Planck:2018vyg}. An important difference between the EZmocks and the Abacus suite is that the latter implements a more accurate prescription for fiber assignments \cite{Pinon:2024wzd,Bianchi:2024fnl}, whereas a fast assignment scheme is used in the EZmocks. 
Furthermore, DESI reports that the numerical covariances estimated from the EZmocks differ from semi-analytical predictions tuned to match the data. For this reason, the official DESI analysis employs the EZmocks covariance with a rescaled amplitude, between 1.15 and 1.39 depending on the tracer, affecting conservatively all bins \cite{Forero-Sanchez:2024bjh,DESI:2024jxi}. In this work, we refer to the latter as the inflated covariance. Finally, DESI DR1 includes an additional term to the covariance for the combination of NGC+SGC to account for residual effects due the HOD modelling in the mocks~\cite{Findlay:2024oev}.

\paragraph{Combined spectra} When two or more independent power spectra $P(k)$ are combined into a single data vector, \emph{e.g.} NGC plus SGC, or different redshift bins, we use inverse covariance weighting,
\begin{align}\label{eq:comb}
  P = \frac{\sum_s C_s^{-1} P_s}{\sum_s C_s^{-1}}\ ,
\end{align}
where the index $s$ runs over the selected samples to be combined, and $C_s$ is the corresponding covariance matrix.
This procedure is by definition optimal, but it is slightly different than the one adopted by DESI, which combines datasets weighting by a proxy for the effective volume of the different measurements \cite{DESI:2024jxi}. Both approaches are unbiased as long as the same procedure is applied to the reference theory data vector and on the mock measurements when estimating the combined covariance. 
When restricting the search to a subset of power-spectrum multipoles, the covariance in~\eqref{eq:comb} is restricted to the same subset to avoid uncertainties from noisy cross-multipole correlation estimates.

\begin{figure*}
    \includegraphics[width = 0.85 \textwidth]{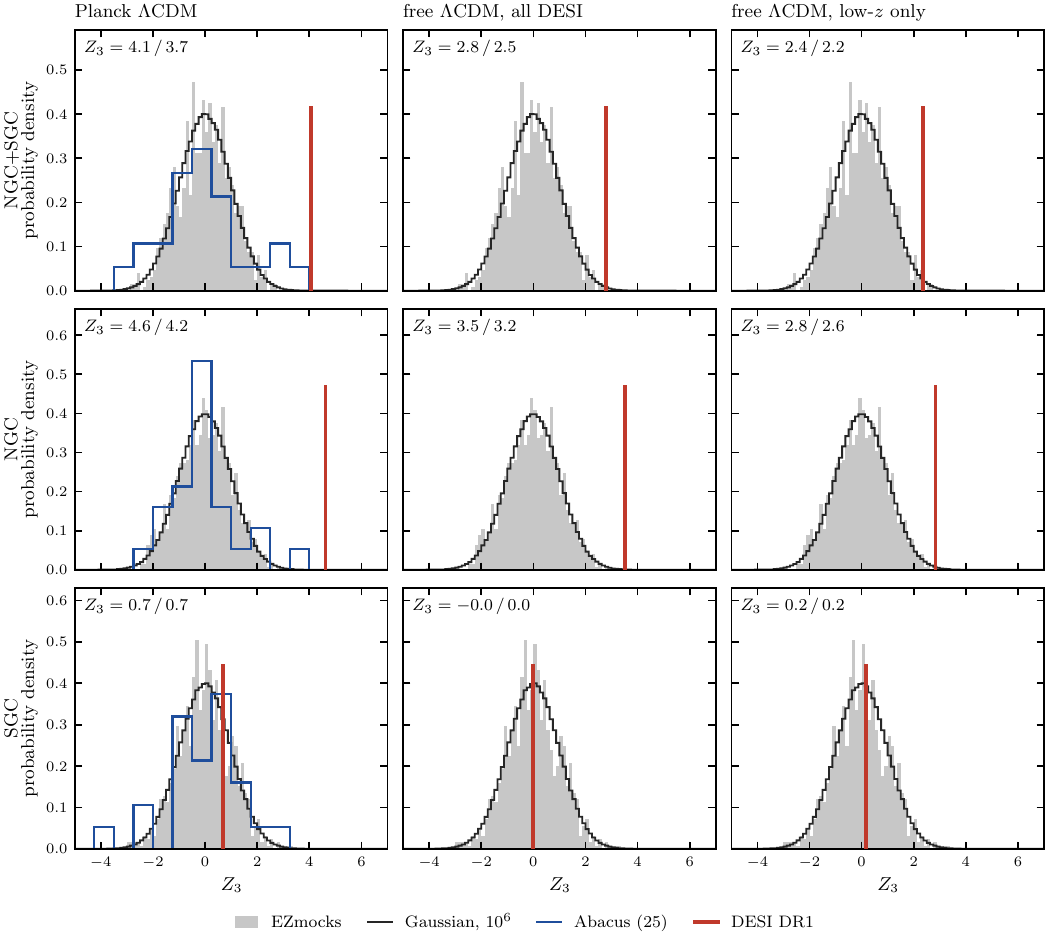}
    \caption{Distributions of the excess $Z_3$ of the three bins $k = 0.1175,\,0.1225,\,0.1275\,\Mpc$ of the combined low-$z$ tracers across the EZmocks (grey) and Gaussian Monte-Carlo realisations (black) compared to the measured value on DESI data (red). Top-to bottom rows show different sky combinations, NGC+SGC, NGC, and SGC. Different columns correspond to variations of the underlying reference cosmological model. For reference, the distributions over the 25 Abacus mocks is shown in blue.
    In each panel, we report the three-bin excess significance $Z_3$ of the DESI data computed using the plain/inflated covariance.
    \label{fig:hist}}
\end{figure*}

\begin{figure*}
    \includegraphics[width=\textwidth]{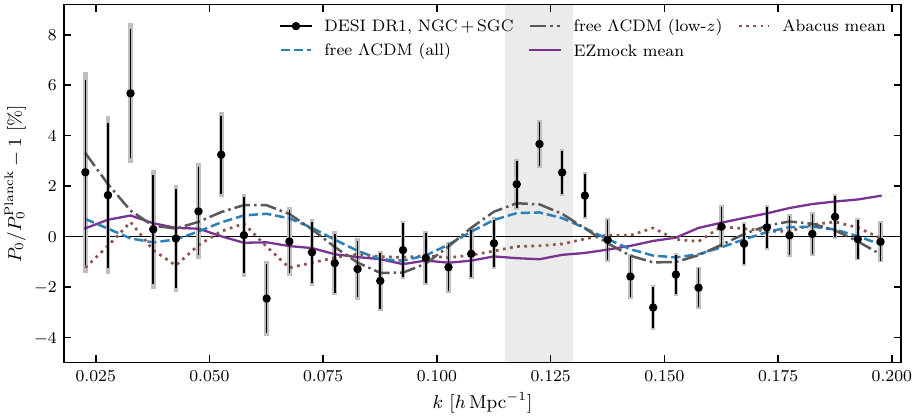}
    \caption{Relative difference between the measured monopole in NGC+SGC for the three low-$z$ tracers combined and the EFTofLSS best fit assuming a \textit{Planck} cosmology. Errorbars for the data points are represented both for the plain covariance (black) and for the inflated covariance (grey bands), showing that the difference is tiny. Additional curves show the other reference templates used in this work.} 
    \label{fig:ratio}
\end{figure*}

\subsection{Statistical methods}
\label{sec:stats}

Our analysis is based on the search for patterns in the residual $r$ defined by
\begin{align}
    r = d -\mu\,,
\end{align}
where $d$ is a measured power spectrum in the data, \textit{i.e.} the monopole $P_0(k)$ and/or the quadrupole $P_2(k)$ of a given tracer in a patch of the sky, and $\mu$ is a reference template. We consider the following choices for $\mu$:

\begin{itemize}
    \item The EZmocks mean over $1000$ realisations;
    \item The Abacus mean of 25 realisations;
    \item A \textit{Planck} 2018 $\Lambda$CDM best-fit cosmology power spectrum, obtained by fitting the one-loop EFTofLSS model to the data;
    \item A best-fit one-loop EFT power spectrum fitted to the data with a free flat $\Lambda$CDM cosmology.
\end{itemize}
The best-fit power-spectrum references are obtained from an EFT modelling at one loop via \textsc{PyBird}\footnote{\url{https://github.com/pierrexyz/pybird}}~\cite{DAmico:2020kxu,Reeves:2025bxn,Lai:2024bpl}, carrying additional 9 nuisance parameters, per sky and per redshift bin, which marginalise over small-scale uncertainties related to non linearities in the dark matter and galaxy density field~\cite{Baumann:2010tm,Carrasco:2012cv,Perko:2016puo,Chen:2020zjt}. 
In those fits, we use the covariances estimated from the EZmocks. 
The inverse of the covariance matrix is corrected with the Hartlap factor~\cite{Hartlap:2006kj}, and resulting posterior distributions are further corrected with the Percival factor~\cite{Percival:2013sga}. 
Notice that the EZmocks were mainly built to estimate the power spectrum covariance and therefore their mean could be less accurate than the other templates we consider, meaning for example that a poor $\chi^2$ could just be the result of an overall mismatch of the EZmock mean to the data rather than a feature in the data at some specific scales.

For each residual $r_i$ in the $i$-th $k$-bin we then define the pull $z_i = r_i / \sigma_i$, where $\sigma_i$ is the uncertainty of the measurement $d_i$.
We are interested in patterns of consecutive neighbouring points over $w$ bins, but we do not a priori where to look nor how wide the width $w$ should be. Obviously Fig.~\ref{fig:ratio} is pretty telling on where the residuals between the data and a reference \textit{Planck} cosmology are maximised,  but doing so would imply that we identified a given region \emph{after} looking at the data.
For this reason we first construct the summed residuals over $w$ consecutive bins starting on bin $j$,
\begin{align}\label{eq:def-Z}
 Z_{j,w} = \frac{1}{\sqrt{R_{j,w}}} \sum_{i=j}^{j+w-1} z_i  \ ,
\end{align}
with the weighting $R_{j,w}$ accounting for the correlation between neighbouring bins,
\begin{align}
    R_{j,w} = \sum_{k=j}^{j+w-1} \sum_{l=j}^{j+w-1} \rho_{kl}\,,
\end{align}
where $\rho_{kl} = C_{kl}/(\sigma_k\sigma_l)$ is the correlation matrix between bin $k$ and $l$, with $C_{kl}$ the corresponding covariance element.
As a rule of thumb, adjacent $k$-bins are roughly 50\% correlated around $k \sim 0.12 \,\Mpc$. Under the null hypothesis, $Z_{j,w}$ is Gaussian distributed with zero mean and unit variance. Smaller values of the width $w$ are sensitive to localised features in the residual pattern, while larger values preferentially pick up overall offsets between the data and the reference theory vector. In this work we present results with width $w$ ranging from 1 to 5, corresponding to 170 values of $Z_{j,w}$ in a given measurement of the power spectrum. 
We checked that none of our conclusions depend on this choice by varying $w$ all the way to 36, finding that global values drops by at most $0.07\sigma$, and the resulting maximum stays at the same position. 
For the official binning of the DESI power spectra, $
\Delta k = 0.005 \, \Mpc$, $w=5$ roughly corresponds to one half of a BAO wiggle period. 
Notice that the sliding pull $Z_{j,w}$ is sign sensitive, and it therefore picks up coherent signals. To account for LEE we then take $Z = \text{max} |Z_{j,w}|$ and compute the corresponding \emph{global} $p$-value by repeating the same search in the mocks, and then count how many realisations have $Z>Z_{\rm data}$. Note that the finite number of mocks limits how well we can test the tail of the distribution, which for $N_{\rm mocks} = 10^3 $ corresponds roughly to $3.3\sigma$. Significance beyond this threshold are estimated by drawing additional samples via Monte Carlo assuming that the tail of the distribution is Gaussian. The global $p$-value is then computed for the reference templates defined above and for various data combinations, as discussed in the next section.

\begin{table*}
\centering
\small
\setlength{\tabcolsep}{4pt}
\begin{tabular}{llcccccc}
\toprule
  & & \multicolumn{6}{c}{fixed window $k = 0.1175$--$0.1275\,h\,\mathrm{Mpc}^{-1}$ (local)} \\
  \cmidrule(lr){3-8}
  & & \multicolumn{2}{c}{$0<\nu<1/3$} & \multicolumn{2}{c}{$1/3<\nu<2/3$} & \multicolumn{2}{c}{$2/3<\nu<1$} \\
  \cmidrule(lr){3-4}\cmidrule(lr){5-6}\cmidrule(lr){7-8}
  & Reference & $A$ [\%] & $Z_3$ & $A$ [\%] & $Z_3$ & $A$ [\%] & $Z_3$ \\
\midrule
  \multicolumn{8}{l}{\textbf{NGC\,+\,SGC}} \\
  & EZmocks & $+1.6\pm1.2$ & $1.5\,/\,1.3$ & $+2.9\pm0.9$ & $3.1\,/\,3.0$ & $+5.6\pm1.1$ & $5.3\,/\,4.8$ \\
  & Abacus & $+3.7\pm1.2$ & $3.1\,/\,2.9$ & $+3.0\pm1.0$ & $3.2\,/\,3.2$ & $+2.8\pm1.1$ & $2.7\,/\,2.5$ \\
  & Planck $\Lambda$CDM & $+2.8\pm1.2$ & $2.4\,/\,2.2$ & $+2.1\pm0.9$ & $2.2\,/\,2.1$ & $+3.3\pm1.0$ & $3.2\,/\,2.8$ \\
  \midrule
  \multicolumn{8}{l}{\textbf{NGC}} \\
  & EZmocks & $+1.8\pm1.4$ & $1.3\,/\,1.2$ & $+3.5\pm1.2$ & $3.0\,/\,2.8$ & $+6.4\pm1.3$ & $5.0\,/\,4.5$ \\
  & Abacus & $+3.7\pm1.5$ & $2.5\,/\,2.4$ & $+3.5\pm1.2$ & $3.0\,/\,2.9$ & $+3.4\pm1.3$ & $2.7\,/\,2.5$ \\
  & Planck $\Lambda$CDM & $+3.5\pm1.5$ & $2.4\,/\,2.2$ & $+3.2\pm1.1$ & $2.8\,/\,2.6$ & $+4.8\pm1.3$ & $3.8\,/\,3.5$ \\
  \midrule
  \multicolumn{8}{l}{\textbf{SGC}} \\
  & EZmocks & $+1.3\pm2.0$ & $0.7\,/\,0.7$ & $+2.2\pm1.6$ & $1.3\,/\,1.3$ & $+4.3\pm1.8$ & $2.4\,/\,2.2$ \\
  & Abacus & $+3.8\pm2.1$ & $1.8\,/\,1.8$ & $+2.3\pm1.6$ & $1.4\,/\,1.5$ & $+1.7\pm1.7$ & $1.0\,/\,0.9$ \\
  & Planck $\Lambda$CDM & $+1.9\pm2.0$ & $0.9\,/\,0.9$ & $+0.4\pm1.6$ & $0.2\,/\,0.3$ & $+0.6\pm1.7$ & $0.3\,/\,0.2$ \\
\bottomrule
\end{tabular}
\caption{Amplitude $A$ and significance $Z_3$ of the excess in the three bins $k = 0.1175$-$0.1275\,\Mpc$ for power-spectrum wedges,~\eqref{eq:wedge}, of the combined DESI low-$z$ tracers. The excess amplitude is estimated as the mean relative difference from the reference over the three bins, with the standard deviation estimated from the EZmocks (plain covariance). 
An isotropic excess has the same fraction in every column. Putting the EZmocks reference aside, for which the quoted excesses are biased by a poor match between its own quadrupole to the measured one, a similar level of excess is found in every wedges, providing no indication that the excess carries LOS dependence. 
}
\label{tab:bump_isotropy}
\end{table*}

Other statistics we use are related to the local or global values of the $\chi^2$, which are, however, sign blind. The latter is simply defined by
\begin{align}
    \chi^2 = \sum_{i,j} r_i C_{ij}^{-1}r_j \ ,
\end{align}
where the sums run over the measured data points, for example the 36 bins of the monopole of a given tracer in a given sky. We then ask what fraction of the mocks has $\chi^2 > \chi^2_{\rm data}$, again extrapolating the tail of the mock distribution as being Gaussian. 

Alternatively, we could ask how unusual a set of $w$ consecutive bins starting at the $j$-th bin is on its own by computing 
\begin{align}
\chi^2_{j,w} = \sum_{k=j}^{j+w-1}\,\sum_{l=j}^{j+w-1}
  z_k \left[\big(\rho_{(j,w)}\big)^{-1}\right]_{kl} z_l \ ,
\end{align}
where $\rho_{(j,w)}$ is the $w\times w$ sub-matrix of $\rho$ with rows and columns
$j,\dots,j+w-1$, that is inverted after the restriction.
A related question is how unusual those $w$ consecutive bins are given the rest of the dataset of $n_{\rm data}$ points,
\begin{align}
    \Delta \chi^2_{j,w} = \chi^2 - \chi^2_{j,n_{\rm data}-w}\,.
\end{align}
In the following, we will refer to the last two options as sliding $\chi^2$ or sliding $\Delta \chi^2$, and both are evaluated at global significance following the same prescription of the other statistics.

\begin{table*}
\centering
\small
\setlength{\tabcolsep}{3.5pt}
\begin{tabular}{lcccccccc}
\toprule
  Region & \multicolumn{2}{c}{BGS} & \multicolumn{2}{c}{LRG1} & \multicolumn{2}{c}{LRG2} & \multicolumn{2}{c}{combined} \\
  \cmidrule(lr){2-3}\cmidrule(lr){4-5}\cmidrule(lr){6-7}\cmidrule(lr){8-9}
  & $A$ [\%] & $Z_3$ & $A$ [\%] & $Z_3$ & $A$ [\%] & $Z_3$ & $A$ [\%] & $Z_3$ \\
\midrule
  NGC-DECaLS & $+4.8\pm2.3$ & $2.1\,/\,1.8$ & $+4.9\pm1.8$ & $2.7\,/\,2.6$ & $+4.2\pm1.5$ & $2.8\,/\,2.6$ & $+4.5\pm1.0$ & $4.4\,/\,4.0$ \\
  NGC-BASS & $+0.0\pm2.6$ & $0.2\,/\,0.1$ & $-0.8\pm2.7$ & ${-0.2}\,/\,{-0.2}$ & $+3.9\pm2.2$ & $1.7\,/\,1.6$ & $+1.4\pm1.4$ & $1.0\,/\,1.0$ \\
  DECaLS (NGC\,+\,SGC) & $+3.6\pm1.7$ & $2.1\,/\,1.8$ & $+3.6\pm1.3$ & $2.7\,/\,2.6$ & $+2.3\pm1.1$ & $2.1\,/\,1.9$ & $+2.9\pm0.8$ & $3.8\,/\,3.4$ \\
  NGC-BASS\,+\,SGC & $+0.4\pm1.8$ & $0.3\,/\,0.3$ & $+0.7\pm1.6$ & $0.5\,/\,0.4$ & $+1.5\pm1.3$ & $1.1\,/\,1.1$ & $+1.1\pm0.9$ & $1.3\,/\,1.2$ \\
\bottomrule
\end{tabular}
\caption{Excess in the three bins  $k = 0.1175$--$0.1275\,\Mpc$, per tracer and combined, in regions of DESI footprint split by imaging: NGC-DECaLS ($\delta < 32.375^\circ$), NGC-BASS/MzLS ($\delta > 32.375^\circ$) and SGC (DECaLS). Each region is compared with its own EFT best fit based on a \textit{Planck} cosmology. For each tracer and region: amplitude excess $A$ (mean relative difference) and $Z_3$, the significance of the three-bin (plain/inflated covariance).}
\label{tab:regions}
\end{table*}

\begin{table*}
\centering
\small
\setlength{\tabcolsep}{3.5pt}
\begin{tabular}{lcccccccc}
\toprule
  Region comparison & \multicolumn{2}{c}{BGS} & \multicolumn{2}{c}{LRG1} & \multicolumn{2}{c}{LRG2} & \multicolumn{2}{c}{combined} \\
  \cmidrule(lr){2-3}\cmidrule(lr){4-5}\cmidrule(lr){6-7}\cmidrule(lr){8-9}
  & $A_1-A_2$ [\%] & $Z_\Delta$ & $A_1-A_2$ [\%] & $Z_\Delta$ & $A_1-A_2$ [\%] & $Z_\Delta$ & $A_1-A_2$ [\%] & $Z_\Delta$ \\
\midrule
  \shortstack[l]{NGC-DECaLS\\ vs NGC-BASS} & $+4.8$ & $1.4\,/\,1.2$ & $+5.7$ & $1.8\,/\,1.7$ & $+0.4$ & $0.1\,/\,0.1$ & $+3.1$ & $1.8\,/\,1.6$ \\[3pt]
  \shortstack[l]{DECaLS (NGC\,+\,SGC)\\ vs NGC-BASS} & $+3.6$ & $1.1\,/\,1.0$ & $+4.4$ & $1.5\,/\,1.4$ & $-1.5$ & ${-0.6}\,/\,{-0.6}$ & $+1.5$ & $1.0\,/\,0.8$ \\[3pt]
  \shortstack[l]{NGC-DECaLS\\ vs NGC-BASS\,+\,SGC} & $+4.4$ & $1.5\,/\,1.3$ & $+4.2$ & $1.7\,/\,1.6$ & $+2.7$ & $1.4\,/\,1.3$ & $+3.4$ & $2.5\,/\,2.3$ \\[3pt]
\bottomrule
\end{tabular}
\caption{Consistency of the excess between regions (Table~\ref{tab:regions}), per tracer and combined. Given regions $1$ and $2$ with excess amplitude $A_1$ and $A_2$, respectively, the table gives $A_1 - A_2$ and $Z_\Delta = (A_1 - A_2)/\sigma_\Delta$ (plain/inflated covariance), with $\sigma_\Delta$ the standard deviation over the paired EZmock realisations.
}
\label{tab:regions_diff}
\end{table*}

\begin{figure*}
\includegraphics[width = \textwidth]{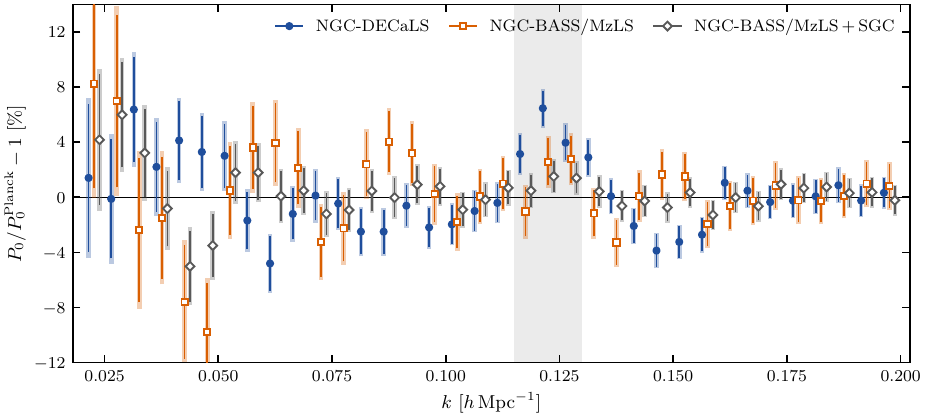}
\label{fig:D_vs_BS_bestfits}
\caption{Low-$z$ tracer power-spectrum monopole combinations after splitting NGC by photometric regions. The data points with errorbars show the relative difference between the measurements and the EFT best-fit reference template assuming \textit{Planck} $\Lambda$CDM cosmology. For reference, despite coming from two different imaging surveys, we also show the combination of NGC-BASS/MzLS plus SGC that has comparable errorbars to NGC-DECaLS.}
\end{figure*}

\section{Results}
\label{sec:results}

\subsection{Power excess/deficit search}

We now discuss our main findings. We start with general combinations of NGC + SGC and the three low-$z$ samples BGS, LRG1 and LRG2. This choice is motivated by the fact that these are the tracers most in tension with CMB data~\cite{DESI:2024hhd}. 

Each statistic is then computed on an single sample or on a combination according to~\eqref{eq:comb}. For the EFT-based reference vector $\mu$ we fit nuisance parameters separately per sample and per sky. This is more conservative than the DESI baseline fits~\cite{DESI:2024jxi}, that use one set of nuisance parameters when analysing NGC and SGC together. Combining measurements maximise the statistical power while keeping the presentation more compact. Individual statistical tests for each tracer are shown in Appendix~\ref{app:tracers}. Results in this section focus on the monopole $P_0$, as the excess is found mainly to be isotropic, as discussed in Sec.~\ref{sec:LOS}.

Fig.~\ref{fig:DR1data} shows, in the left panel, the measured NGC+SGC power spectrum of the combined BGS, LRG1 and LRG2, in this work referred as low-$z$ tracers. Solid curves display EFT best-fit reference template based on the \textit{Planck} cosmology, the $\Lambda$CDM best fit to all DESI tracers (including LRG3, ELG2 and QSO), and the $\Lambda$CDM best fit restricted to the three low-$z$ samples. The portion of the dataset that clearly stands out corresponds to the three bins at $k=0.1175,\,0.1225,\, 0.1275\, \Mpc$, as no $\Lambda$CDM model seems to be able to properly account for them. The right panel shows the residuals with respect to the \textit{Planck} cosmology, this time also including the individual tracers, in both NGC (upper panel) and SGC (lower panel). The excess appears localised in NGC and common to all tracers, while SGC data do not show any significant deviation from the \textit{Planck} cosmology. Estimating how likely this three-bin excess is after seeing the data would, however, provide only a local $p$-value. For this reason, as discussed in Sec.~\ref{sec:stats}, we blindly search for the maximum excess of any combination of neighbouring points and we ask how likely it is compared to any other excess, or deficit, that could appear anywhere along the 36 bins of each measurement of $P_0(k)$. As detailed in Sec.~\ref{sec:stats}, our baseline search has 170 windows of points across the measured monopole for each combination of data.
The net result is that almost all four methods defined in Sec.~\ref{sec:stats} identify the single bin at $k=0.1225\,\Mpc$ as the highest outlier, even after accounting for LEE.\footnote{For few, rare exceptions across all metrics, the dip at $k \sim 0.15 \, \Mpc$, or in combination with the bump at $k \sim 0.12 \, \Mpc$, is preferred to the single-bin excess at $k=0.1225\,\Mpc$, by a slight amount. } The global significances are reported in Table~\ref{tab:bump_main} for all methods and all reference mean vectors. Two set of numbers are provided for each statistic corresponding to the plain/inflated EZmocks covariance, as described in Sec.~\ref{sec:data}. 

For the maximum pull $Z$ in NGC+SGC, we find a global significance that goes from 3.2$\sigma$ for the \textit{Planck} EFT best-fit model to 4.4$\sigma$ for the EZmocks mean. These numbers are reduced by roughly 0.4$\sigma$ using the inflated covariance and by an another 0.1-0.3$\sigma$ including the HOD covariance.\footnote{Re-calibrating the EZmock or Abacus reference amplitude to best fit the data to partly absorb potential mismatches actually raises the global significance by $\sim 1-2\sigma$ in NGC or in NGC + SGC. }
We also find that the four statistics are broadly in agreement on the significance of the excess, as all estimates based on a $\chi^2$ return a significance between 3 and 4.5$\sigma$ using the inflated covariance.

Had we run our analysis on the full DESI data analysis, that is with all-$z$ tracers in the NGC + SGC combination, the search would have indicated the same excess at $k \sim 0.12 \, \Mpc$ as found when restricting the search to the low-$z$ subset, albeit at a lesser significance by about $0.7\sigma$. Accordingly, the pattern distributions in the combination of high-$z$ tracers, or taken individually, namely LRG3, ELG2, and QSO, are consistent with the null hypothesis at $\lesssim 1.4\sigma$ against the EFT references. 

While the single-bin excess at $k = 0.1225 \, \Mpc$ is what the blind search maximises, a one-bin statistic is sensitive to how the data are binned, and any real, physical feature should naturally be more than one bin wide.\footnote{Conversely, we cannot exclude smaller features, as this would have required remeasuring the data and the window functions on a finer $k$-grid. We have conservatively restricted our analysis on the baseline DESI choice for the binning of the measurements.} For this reason, in the remainder of this work we will focus on the three-bin excess at wavenumber $k = 0.1175,\,0.1225,\,0.1275\,\Mpc$, whose combined pull will be referred to, with a slight abuse of notation, as $Z_3$. The significance of $Z_3$ is very similar to, albeit lower than, the maximum $Z$, both locally and globally.

A visual representation of the significance of the excess is Fig.~\ref{fig:hist}, showing the distributions of $Z_3$ across the 1000 EZmocks, the 25 Abacus realisations, or Gaussian realisations, compared to $Z_3$ measured on the DESI low-$z$ tracer data. From Table~\ref{tab:bump_main} and Fig.~\ref{fig:hist}, we appreciate how virtually no mocks or Gaussian samples are as extreme as the data given the \textit{Planck} reference.

As anticipated by Fig.~\ref{fig:DR1data}, the three-bin excess is mostly present in NGC, with local or global evidence in the ballpark of 4$\sigma$, while its significance in SGC remains smaller than 1$\sigma$ across all EFT references.
This suggests caution in interpreting the excess in NGC+SGC as an indication of new physics, either at late times or primordial \cite{Ballardini:2026onp}, since new physics would appear in all tracers (including higher-redshift LRG3, ELG and QSO), and moreover in all parts of the sky. 
Nevertheless, it is interesting to see whether the excess can be absorbed by a shift in cosmological parameters within $\Lambda$CDM. We therefore run our 4 statistics taking the best-fit $\Lambda$CDM model to all the DESI data as the reference template, as well as a best fit to the low-$z$ bins only. The results, shown in Table~\ref{tab:bump_main} and in the centre and right columns of Fig.~\ref{fig:hist} (see also App.~\ref{app:tracers}) indicate that varying the $\Lambda$CDM parameters can account for most part of the three-bin excess, in particular if BGS, LRG1 and LRG2 are fitted separately. For the combined low-$z$ samples, the excess is $\sim 2\sigma$, down from $4\sigma$ with a \textit{Planck} Cosmology. A similar conclusion is reached if we adopt an evolving Dark Energy equation of state following Refs.~\cite{Chevallier:2000qy,Linder:2002et}, which reduce the excess in the data to $\sim1.5\sigma$.

Fig.~\ref{fig:ratio} shows the residuals between combined NGC+SGC measurements of the three low-$z$ bins and the reference templates considered in this work. The \textit{Planck} cosmology, either from the mocks or the analytical template, stays pretty flat around the peak at $k\sim0.12\,\Mpc$ and the subsequent dip at $k\sim0.15\,\Mpc$, while a free $\Lambda$CDM model is able to absorb most of this coherent oscillation through a shift in the $\omega_m-h$ plane compared to \emph{Planck}.

Appendix~\ref{sec:BOSS} shows additional tests on the DESI excess in the BOSS data, while Appendix~\ref{sec:Pslash} presents other intriguing features appearing at $k\ge 0.2\,\Mpc$.
\subsection{LOS dependence of the excess}\label{sec:LOS}
In an effort to understand the origin of this feature, we ask whether the excess we see is isotropic with respect to the direction of the line of sight (LOS) $\hat{n}$, as parametrised by $\nu = \hat{k}\cdot \hat{n}$. Having already accounted for the LEE, we can now quote local significances for $Z_3$. 
The results are shown in Table~\ref{tab:bump_isotropy} for different combinations of data probing different values of $\nu$. 
Here we define the power spectrum wedges $P^{[\nu_{\rm min},\nu_{\rm max}]}(k)$ as a linear combination of the power spectrum multipoles, 
\begin{equation}
\label{eq:wedge}
    P^{[\nu_{\rm min},\nu_{\rm max}]}(k) = \sum_{\ell} M^{[\nu_{\rm min},\nu_{\rm max}]}_\ell \, P_\ell(k) \ , 
\end{equation}
where the transformation matrix is defined as
\begin{equation}
    M^{[\nu_{\rm min},\nu_{\rm max}]}_\ell = \frac{1}{\nu_{\rm max}- \nu_{\rm min}} \int_{\nu_{\rm min}}^{\nu_{\rm max}} d\nu \, \mathcal{L}_\ell(\nu) \ . 
\end{equation}
The conclusion is that the excess is of similar amplitude for different values of $\nu$, indicating no evidence for a particular excess in a direction with respect to the line of sight, in all combinations of data and for all reference templates, except for the EZmock mean where the significance is driven by the quadrupole $P_2(k)$ being very off from the data.
The apparent isotropy of the signal works against the interpretation of the bump as a systematic effect living in the plane of sky, $\nu~\sim 0$ (angular systematics) or along the LOS, $\nu~\sim 1$ (radial systematics). 
Moreover, we note that it is unlikely that a systematics would imprint an excess at the same physical scale with a similar amplitude at the three different redshifts spanned by DESI low-$z$ tracers. 

\begin{figure*}
\includegraphics[width = \textwidth]{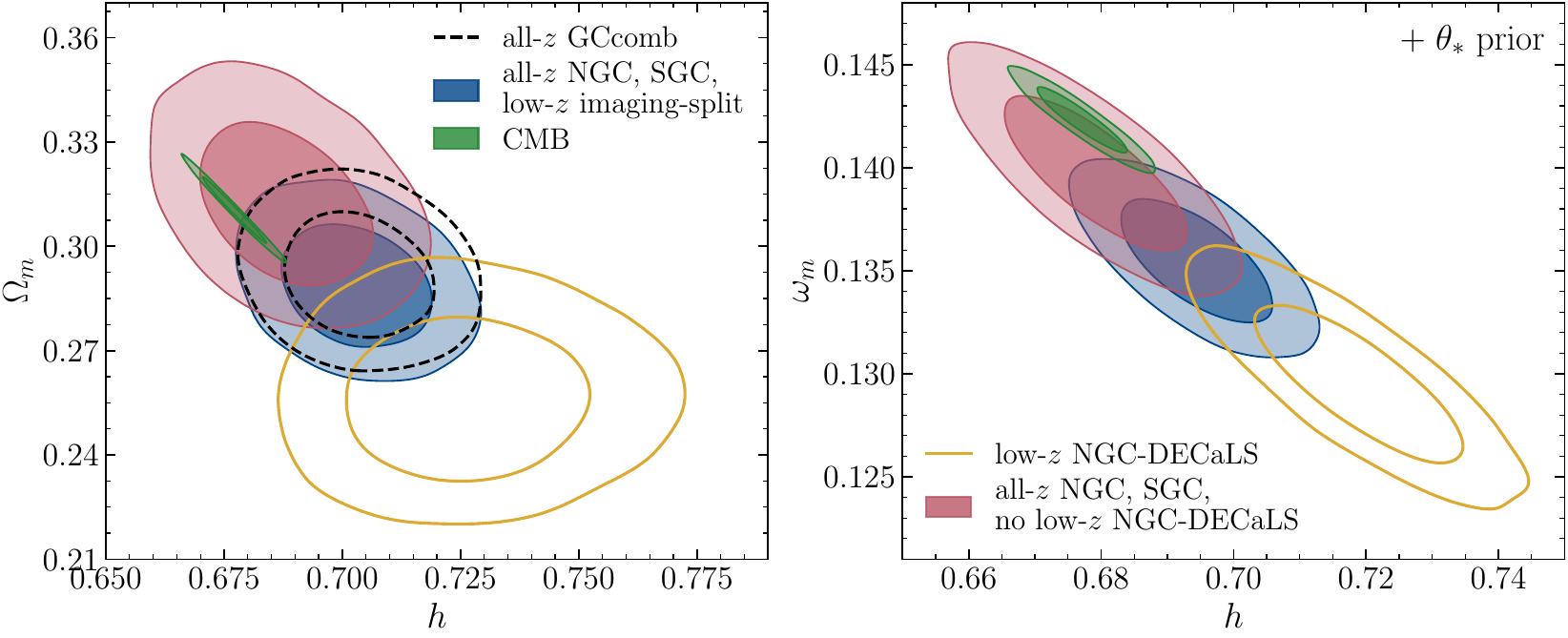}
\caption{$\Lambda$CDM results from DESI DR1 full-shape power spectrum analyses for various sample combinations shown in the $\Omega_m -h$ plane (\textit{left}) and in the $\omega_m-h$ plane including the acoustic angle $\theta_*$ information from CMB data (\textit{right}). 
All-$z$ denotes the six DESI tracers while low-$z$ corresponds to the subset BGS, LRG1, and LRG2. 
Our analysis splits each tracers in GC patches, NGC and SGC, with the low-$z$ tracers in NGC are further splitted into two imaging regions, DECaLS and BASS/MzLS, wherein each resulting sample is assigned a set of free EFT parameters. 
The full combination is compared to the fiducial DESI settings (GCcomb). 
CMB constraints from \textit{Planck} + ACT are shown for comparison.
}
\label{fig:cosmo}
\end{figure*}

\subsection{Imaging dependence of the excess}
\label{sec:imaging}
One property BGS, LRG1 and LRG2 have in common is their photometric selection \cite{Myers:2022azg,Dey2019,BASS}. NGC photometry is split at around DEC $\sim 32^\circ$ between two imaging surveys: DECaLS \cite{Dey2019} below $\sim 32^\circ$ and BASS/MzLS \cite{BASS} above. NGC is much more complete in the DECaLS footprint for DR1, which therefore carries most of the constraining power. It is worth stressing that the systematic weights and the redshift distributions are matched per imaging area \cite{DESI:2024aax,Ross:2024nlf}.  Although they carry different photometry, we also combine NGC-BASS with SGC as their combination has error bars comparable to the ones in NGC-DECaLS. 
We run our statistical search over these different areas, and a summary of the results is shown in Table~\ref{tab:regions}. Compared to the EFT best fit assuming  a \textit{Planck} cosmology, we find that the combined low-$z$ tracers in the NGC-DECaLS region show an excess as large as the whole NGC, at around $4\sigma$, whereas the BASS region is consistent with zero residual. 
If we combine DECaLS targets in NGC and SGC, the excess is still detected at high significance. On the other hand, the combination of NGC-BASS with SGC, which has approximately the same effective volume of NGC-DECaLS, show no deviation from the reference template.

Defining a new pull $Z_\Delta = (A_1 - A_2)/\sigma_\Delta$, where $A_1$ and $A_2$ are the amplitudes of the excess in two regions $1$ and $2$, and $\sigma_\Delta$ is the standard deviation of $A_1 - A_2$ over the paired EZmock realisations, we can also ask whether different patches are compatible. Table~\ref{tab:regions_diff} shows that the amplitude of the excess between two regions is always within $\lesssim 2\sigma$, although this result is mostly driven by the large statistical uncertainties of the BASS/MzLS patch. The one exception is the comparison between NGC-DECaLS and NGC-BASS+SGC which are in mild tension at the $\sim 2.5\sigma$ level. Fig.~\ref{fig:D_vs_BS_bestfits} indeed shows that the measurements of the power spectrum monopole in different imaging regions are broadly in agreement with each others.
A further tracer breakdown in Table~\ref{tab:regions} shows that LRG2 carries an excess in DECaLS, and, to a lesser extent, in BASS, while BGS and LRG1 have an excess only in DECaLS.
From this preliminary analysis, we conclude that it is not possible at the moment to identify the excess as an imaging systematic. 
This aligns with the observation that the excess appears at the same comoving scales across different redshifts and is present only in low-$z$ tracers, disfavouring angular systematics as a potential source.

\begin{table*}
\centering
\small
\begin{tabular}{@{}lccccc@{}}
\toprule
 & $\omega_{\rm cdm}$ & $h$ & $\sigma_8$ & $n_s$ & $\Omega_m$ \\
\midrule
\textit{Planck} + ACT
 & $0.1191\pm0.0011$ & $0.6770\pm0.0046$ & $0.8140\pm0.0045$
 & $0.9713\pm0.0037$ & $0.3105\pm0.0064$ \\
\midrule
DESI all-$z$
 & $0.1201\pm0.0061$ & $0.703\pm0.011$ & $0.801\pm0.033$
 & $0.988\pm0.029$ & $0.289\pm0.012$ \\
+ no low-$z$ NGC-DECaLS
 & $0.1253\pm0.0072$ & $0.688\pm0.012$ & $0.814\pm0.035$
 & $0.976\pm0.031$ & $0.313\pm0.016$ \\
Only low-$z$ NGC-DECaLS
 & $0.1130\pm0.0105$ & $0.727\pm0.017$ & $0.717\pm0.084$
 & $0.977\pm0.037$ & $0.257\pm0.016$ \\
\midrule
\multicolumn{6}{@{}l}{--- With $\theta_*$ prior --- } \\
DESI all-$z$
 & $0.1130\pm0.0019$ & $0.694\pm0.008$ & $0.804\pm0.033$
 & $1.008\pm0.025$ & $0.281\pm0.010$ \\
+ no low-$z$ NGC-DECaLS
 & $0.1172\pm0.0024$ & $0.679\pm0.009$ & $0.816\pm0.035$
 & $0.997\pm0.026$ & $0.303\pm0.013$ \\
Only low-$z$ NGC-DECaLS
 & $0.1070\pm0.0025$ & $0.719\pm0.010$ & $0.706\pm0.083$
 & $0.985\pm0.035$ & $0.251\pm0.012$ \\
\bottomrule
\end{tabular}
\caption{$68\%$-credible intervals (mean and standard deviation) of $\Lambda$CDM parameters from DESI DR1 full-shape power spectrum analyses for various sample combinations as described in Fig.~\ref{fig:cosmo} obtained with a BBN prior on $\omega_{\rm b}$ (prior-dominated, not shown) and a $10 \times $ \textit{Planck} prior on $n_s$. 
CMB constraints from \textit{Planck} + ACT are shown for comparison. }
\label{tab:cosmo}
\end{table*}

\subsection{Cosmological parameters}

Having identified an unusually large power excess concentrating in power-spectrum measurements from the DECaLS NGC sky region of low-$z$ tracers (BGS, LRG1, LRG2), we ask  how compatible are the resulting cosmologies between this subset and the rest of DESI DR1 full-shape data under the flat $\Lambda$CDM model. 
Using a Big-Bang Nucleosynthesis prior on the baryons abundance $\omega_{\rm b}$, a $10 \times $\textit{Planck} prior on the spectral tilt $n_s$, and with the neutrino masses fixed to their minimal value, we estimate the posterior distributions of the DM abundance, reduced Hubble constant, and primordial log-amplitude $\{\omega_{\rm cdm}, h, \ln (10^{10}A_s)\}$ using large flat priors. 
We quote our results using derived quantities, notably the fractional matter abundance $\Omega_m$ and the clustering amplitude $\sigma_8$. 
Additional independent sets of EFT parameters per sky regions and tracers are marginalised over within conservative Gaussian priors as specified in Ref.~\cite{Clini:2026kdj}, where additional details on the \textsc{PyBird} DESI DR1 full-shape likelihood we use can be found. 
Resulting posterior distributions are computed with respect to a Jeffreys prior measure as implemented in Ref.~\cite{Reeves:2025bxc} to avoid large prior volume projection effects from nuisance marginalisation. 
We reiterate here that, in our analysis, to each sky region is associated a covariance estimated from the EZmocks and window functions estimated from the random catalogs, both restricted to the same region. 

Results are shown in Fig.~\ref{fig:cosmo} and Table~\ref{tab:cosmo}. 
First of all, on the full DESI DR1 full-shape dataset, our analysis, where skies are split in GC regions and further split in imaging regions for low-$z$ tracers,  closely match the results obtained with the official DESI DR1 settings~\cite{DESI:2024jxi} where NGC and SGC, combined via a relative normalisation, share one set of EFT parameters per redshift bin. 
On the other hand, we find, in the $\Omega_m - h$ plane, that the low-$z$ DECaLS NGC region is in moderate tension with the rest of DESI full-shape data at the $2.5\sigma$ level.  
This internal discrepancy results in a $2.8\sigma$ difference in $\omega_m = \Omega_m h^2$ when imposing a Gaussian prior on the angular acoustic scale $\theta_\star$ centred on CMB preferred values. 
Compared to CMB data from the combination of \textit{Planck} PR3 plus ACT DR6 considered in Ref.~\cite{DESI:2025gwf}, the DESI DR1 data from low-$z$ DECaLS NGC is found to be discrepant at the $3.6\sigma$ level in the $\Omega_m - h$ plane, and at $4.2\sigma$ when including the acoustic scale information, with $\omega_m$ shifted by $4.6\sigma$ in the latter case. 
This is to be contrasted with the rest of DESI data, found to be consistent with CMB data at $\lesssim 0.8\sigma$ in both cases (with $\omega_m$ consistent at $0.95\sigma$). 
For reference, the full DESI full-shape combination yields a posterior on $\Omega_m - h$ consistent at $1.9\sigma$ with CMB results, a tension that raises to $2.6\sigma$ when including $\theta_*$ information, with $\omega_m$ shifted up to $3\sigma$. 

We conclude this section stressing again that the low-$z$ DECaLS NGC subset was selected \textit{a posteriori}, following our initial blind feature scan, as the departure from the \textit{Planck} $\Lambda$CDM preferred cosmology appeared to be concentrated in this subset. 
Given this selection, a relatively large tension with CMB data at the level of the cosmological posteriors is perhaps to be expected. 
It is nevertheless worth noting that  the cosmological constraints inferred from this subset differs at the $2.5\sigma$ level with the rest of DESI full-shape data, the latter being consistent with CMB observations.

\section{Outlook}
\label{sec:outlook}
In this work, we have taken a first step towards a more comprehensive reanalysis of DESI DR1 data. Our main focus has been understanding where the tension with CMB data lives at the level of the power-spectrum measurements. We have defined a battery of statistical tests that look blindly for departures with respect to reference templates built assuming the \textit{Planck} $\Lambda$CDM preferred cosmology, and performed the search accounting for possible look-elsewhere effects. Our main finding is that in the combined power-spectrum monopole of the three low-$z$ tracers in DESI DR1, \emph{i.e.} BGS, LRG1, LRG2, the three consecutive bins $k= 0.1175,\,0.1225,\,0.1275\,\Mpc$ shows an excess with a global significance of $3$-$4\sigma$ depending on the adopted reference template and statistics. This excess is present at significance only in the North Galactic Cap (NGC), with the South Galactic Cap remaining consistent within fluctuations at the same three bins. Although this last result calls against an explanation of the tension between DESI and CMB data in terms of new physics, we checked that freeing the $\Lambda$CDM parameters or varying the equation of state of Dark Energy can bring the excess down to roughly $1.5\sigma$ when restricting the fit to DESI low-$z$ tracers. 
The excess appears isotropic, with a similar amplitude when looked at in various directions with respect to the line-of-sight, and appears at the same physical comoving scale in all the three low-$z$ bins. A splitting by photometry then indicates that the excess seems to concentrate in the NGC-DECaLS region at a high significance of $\sim 4\sigma$, while NGC-BASS remains compatible with no feature within $1\sigma$. The two regions remain broadly compatible, at roughly the $2\sigma$ level, due to the larger errorbars in the measurements once split by imaging. We tested that the excess persists all the way to DEC $\lesssim 10^\circ$, significantly below the split between DECaLS and BASS at $\sim 32^\circ$. Based on the statistics at hand, it is at this stage not possible to claim any evidence for a systematic origin of the excess. As the new-physics interpretation appears disfavoured in particular by the absence of a signal in SGC, we speculate that the tension between CMB and DESI might be due to an anomalously large fluctuation in NGC.

Finally, we ran an exploratory full-shape analysis by removing certain parts of the datasets, looking for shifts in the cosmological parameters across regions with different significance of the excess. Our main result is that the NGC-DECaLS region of the three low-redshift tracers prefers a lower value of $\omega_m$ and a higher value of $h$ at the $2.5\sigma$ level compared to the rest of DESI DR1, which is instead compatible with \emph{Planck}.

Perhaps a limitation of the present analysis is that we have only considered pre-reconstruction measurements.   
We leave analogous studies as conducted in this paper on post-reconstruction measurements for future work. 
The increased sky coverage and completeness of future DESI data releases, together with the much-anticipated Euclid cosmological DR1 release in summer 2027, will shed light on the ins and outs surrounding this intriguing, unusual power excess in observations of the low-redshift Universe.

\acknowledgments
We thank Davide Bianchi, Luigi Guzzo and Martin White for useful conversations.
FV acknowledges support by the Excellence Cluster ORIGINS - EXC-2094 - 390783311.
PZ acknowledges support from Fondazione Cariplo under the grant No 2023-1205. This work made use of Anthropic Claude Opus 5.5 to assist with the data analysis and the preparation of figures and tables. The authors are solely responsible for the results presented here.

This research used data obtained with the Dark Energy Spectroscopic Instrument (DESI). DESI construction and operations is managed by the Lawrence Berkeley National Laboratory. This material is based upon work supported by the U.S. Department of Energy, Office of Science, Office of High-Energy Physics, under Contract No.~DE–AC02–05CH11231, and by the National Energy Research Scientific Computing Center, a DOE Office of Science User Facility under the same contract. Additional support for DESI was provided by the U.S. National Science Foundation (NSF), Division of Astronomical Sciences under Contract No.~AST-0950945 to the NSF’s National Optical-Infrared Astronomy Research Laboratory; the Science and Technology Facilities Council of the United Kingdom; the Gordon and Betty Moore Foundation; the Heising-Simons Foundation; the French Alternative Energies and Atomic Energy Commission (CEA); the National Council of Humanities, Science and Technology of Mexico (CONAHCYT); the Ministry of Science and Innovation of Spain (MICINN), and by the DESI Member Institutions: www.desi.lbl.gov/collaborating-institutions. The DESI collaboration is honored to be permitted to conduct scientific research on I’oligam Du’ag (Kitt Peak), a mountain with particular significance to the Tohono O’odham Nation. Any opinions, findings, and conclusions or recommendations expressed in this material are those of the authors and do not necessarily reflect the views of the U.S. National Science Foundation, the U.S. Department of Energy, or any of the listed funding agencies.

\appendix

\section{Full tables per tracer and per sky}
\label{app:tracers}
For completeness, we report here the significance of the excess analogous to Table~\ref{tab:bump_main} in the individual tracers BGS, LRG1, and LRG2 in Tables~\ref{tab:bump_BGS},~\ref{tab:bump_LRG1}, and~\ref{tab:bump_LRG2}. 
The reference templates are the same of the main text.

\begin{table*}
\centering
\small
\setlength{\tabcolsep}{4pt}
\begin{tabular}{llccccccc}
\toprule
  & Reference & $Z$ global & $Z$ local & mocks $\geq$ data & $Z_3$ & $\chi^2$ ($\sigma$) & sliding $\chi^2$ & sliding $\Delta\chi^2$ \\
  & & [$\sigma$] & [$\sigma$] & & [$\sigma$, local] & & [$\sigma$, global] & [$\sigma$, global] \\
\midrule
  \multicolumn{9}{l}{\textbf{NGC\,+\,SGC}} \\
  & EZmocks & $1.8\,/\,1.1$ & $3.2\,/\,2.7$ & $71\,/\,264$ & $2.6\,/\,2.2$ & $63.5\,/\,45.7$ ($3.0\,/\,1.5$) & $2.3\,/\,1.2$ & $2.5\,/\,1.6$ \\
  & Abacus & $3.8\,/\,2.9$ & $4.7\,/\,4.0$ & $0\,/\,5$ & $-0.3\,/\,-0.3$ & $74.5\,/\,53.6$ ($3.8\,/\,2.2$) & $4.9\,/\,3.5$ & $3.4\,/\,2.2$ \\
  & Planck $\Lambda$CDM & $1.1\,/\,0.6$ & $2.7\,/\,2.3$ & $270\,/\,582$ & $2.2\,/\,1.9$ & $50.7\,/\,36.5$ ($1.9\,/\,0.8$) & $2.5\,/\,1.3$ & $2.6\,/\,1.6$ \\
  & Free $\Lambda$CDM (all) & $0.4\,/\,0.1$ & $2.2\,/\,1.8$ & $697\,/\,892$ & $1.6\,/\,1.3$ & $46.9\,/\,33.7$ ($1.6\,/\,0.6$) & $2.3\,/\,1.1$ & $2.5\,/\,1.6$ \\
  & Free $\Lambda$CDM (low-$z$) & $0.3\,/\,0.1$ & $2.1\,/\,1.8$ & $735\,/\,916$ & $1.4\,/\,1.2$ & $46.0\,/\,33.1$ ($1.5\,/\,0.5$) & $2.3\,/\,1.2$ & $2.7\,/\,1.7$ \\
  \midrule
  \multicolumn{9}{l}{\textbf{NGC}} \\
  & EZmocks & $1.5\,/\,0.8$ & $3.0\,/\,2.5$ & $155\,/\,416$ & $2.4\,/\,2.0$ & $48.9\,/\,35.2$ ($1.8\,/\,0.7$) & $1.2\,/\,0.6$ & $0.6\,/\,0.2$ \\
  & Abacus & $3.9\,/\,3.0$ & $4.8\,/\,4.1$ & $0\,/\,1$ & $0.2\,/\,0.2$ & $66.6\,/\,47.9$ ($3.2\,/\,1.7$) & $3.6\,/\,2.4$ & $2.4\,/\,1.3$ \\
  & Planck $\Lambda$CDM & $1.1\,/\,0.5$ & $2.7\,/\,2.3$ & $292\,/\,608$ & $2.1\,/\,1.8$ & $44.9\,/\,32.3$ ($1.5\,/\,0.5$) & $0.8\,/\,0.4$ & $0.8\,/\,0.3$ \\
  & Free $\Lambda$CDM (all) & $0.4\,/\,0.1$ & $2.2\,/\,1.9$ & $652\,/\,896$ & $1.6\,/\,1.4$ & $43.0\,/\,30.9$ ($1.3\,/\,0.4$) & $0.4\,/\,0.1$ & $0.6\,/\,0.2$ \\
  & Free $\Lambda$CDM (low-$z$) & $0.8\,/\,0.3$ & $2.5\,/\,2.1$ & $443\,/\,741$ & $1.3\,/\,1.1$ & $43.8\,/\,31.5$ ($1.4\,/\,0.4$) & $0.8\,/\,0.3$ & $0.5\,/\,0.2$ \\
  \midrule
  \multicolumn{9}{l}{\textbf{SGC}} \\
  & EZmocks & $1.6\,/\,0.9$ & $3.0\,/\,2.6$ & $125\,/\,349$ & $0.3\,/\,0.2$ & $61.2\,/\,44.0$ ($2.8\,/\,1.4$) & $1.4\,/\,0.5$ & $2.7\,/\,1.8$ \\
  & Abacus & $2.1\,/\,1.4$ & $3.4\,/\,2.9$ & $43\,/\,165$ & $-1.4\,/\,-1.2$ & $53.5\,/\,38.5$ ($2.2\,/\,0.9$) & $1.6\,/\,0.9$ & $1.9\,/\,1.2$ \\
  & Planck $\Lambda$CDM & $0.2\,/\,0.1$ & $2.0\,/\,1.7$ & $835\,/\,960$ & $0.1\,/\,0.1$ & $46.2\,/\,33.3$ ($1.6\,/\,0.5$) & $0.7\,/\,0.1$ & $1.9\,/\,1.1$ \\
  & Free $\Lambda$CDM (all) & $0.1\,/\,0.0$ & $1.8\,/\,1.5$ & $911\,/\,987$ & $-0.2\,/\,-0.2$ & $45.2\,/\,32.5$ ($1.5\,/\,0.5$) & $0.7\,/\,0.1$ & $2.0\,/\,1.2$ \\
  & Free $\Lambda$CDM (low-$z$) & $0.2\,/\,0.0$ & $1.9\,/\,1.6$ & $886\,/\,983$ & $-0.1\,/\,-0.0$ & $44.4\,/\,32.0$ ($1.4\,/\,0.4$) & $0.7\,/\,0.1$ & $1.8\,/\,1.1$ \\
\bottomrule
\end{tabular}
\caption{As Table~\ref{tab:bump_main}, for BGS alone.}
\label{tab:bump_BGS}
\end{table*}

\begin{table*}
\centering
\small
\setlength{\tabcolsep}{4pt}
\begin{tabular}{llccccccc}
\toprule
  & Reference & $Z$ global & $Z$ local & mocks $\geq$ data & $Z_3$ & $\chi^2$ ($\sigma$) & sliding $\chi^2$ & sliding $\Delta\chi^2$ \\
  & & [$\sigma$] & [$\sigma$] & & [$\sigma$, local] & & [$\sigma$, global] & [$\sigma$, global] \\
\midrule
  \multicolumn{9}{l}{\textbf{NGC\,+\,SGC}} \\
  & EZmocks & $3.2\,/\,2.8$ & $4.3\,/\,4.0$ & $0\,/\,4$ & $2.7\,/\,2.5$ & $83.3\,/\,72.5$ ($4.4\,/\,3.6$) & $2.7\,/\,2.2$ & $3.1\,/\,2.7$ \\
  & Abacus & $1.9\,/\,1.6$ & $3.3\,/\,3.1$ & $56\,/\,118$ & $2.9\,/\,2.7$ & $48.7\,/\,42.4$ ($1.8\,/\,1.2$) & $1.9\,/\,1.6$ & $1.8\,/\,1.3$ \\
  & Planck $\Lambda$CDM & $1.1\,/\,0.9$ & $2.7\,/\,2.5$ & $271\,/\,398$ & $2.3\,/\,2.2$ & $39.9\,/\,34.7$ ($1.0\,/\,0.6$) & $1.1\,/\,0.9$ & $0.8\,/\,0.4$ \\
  & Free $\Lambda$CDM (all) & $0.3\,/\,0.2$ & $2.1\,/\,1.9$ & $776\,/\,856$ & $1.6\,/\,1.5$ & $35.6\,/\,30.9$ ($0.7\,/\,0.4$) & $0.8\,/\,0.5$ & $0.4\,/\,0.2$ \\
  & Free $\Lambda$CDM (low-$z$) & $0.6\,/\,0.4$ & $2.3\,/\,2.1$ & $587\,/\,707$ & $1.3\,/\,1.3$ & $36.4\,/\,31.7$ ($0.8\,/\,0.4$) & $0.8\,/\,0.5$ & $0.4\,/\,0.2$ \\
  \midrule
  \multicolumn{9}{l}{\textbf{NGC}} \\
  & EZmocks & $2.3\,/\,2.0$ & $3.6\,/\,3.3$ & $26\,/\,46$ & $1.6\,/\,1.5$ & $59.0\,/\,51.3$ ($2.6\,/\,2.0$) & $1.2\,/\,0.8$ & $1.5\,/\,1.1$ \\
  & Abacus & $0.6\,/\,0.4$ & $2.3\,/\,2.1$ & $594\,/\,730$ & $1.8\,/\,1.7$ & $45.2\,/\,39.3$ ($1.5\,/\,1.0$) & $0.8\,/\,0.5$ & $1.0\,/\,0.7$ \\
  & Planck $\Lambda$CDM & $1.1\,/\,0.9$ & $2.7\,/\,2.5$ & $268\,/\,398$ & $2.3\,/\,2.1$ & $41.7\,/\,36.2$ ($1.2\,/\,0.7$) & $1.1\,/\,0.9$ & $1.1\,/\,0.6$ \\
  & Free $\Lambda$CDM (all) & $0.4\,/\,0.3$ & $2.2\,/\,2.0$ & $706\,/\,831$ & $1.6\,/\,1.5$ & $38.9\,/\,33.9$ ($1.0\,/\,0.6$) & $0.9\,/\,0.6$ & $0.7\,/\,0.4$ \\
  & Free $\Lambda$CDM (low-$z$) & $0.9\,/\,0.6$ & $2.5\,/\,2.4$ & $398\,/\,524$ & $1.3\,/\,1.2$ & $40.9\,/\,35.6$ ($1.1\,/\,0.7$) & $1.1\,/\,0.7$ & $0.9\,/\,0.5$ \\
  \midrule
  \multicolumn{9}{l}{\textbf{SGC}} \\
  & EZmocks & $3.0\,/\,2.6$ & $4.1\,/\,3.8$ & $7\,/\,12$ & $2.1\,/\,2.0$ & $68.2\,/\,59.3$ ($3.3\,/\,2.6$) & $2.5\,/\,2.1$ & $2.8\,/\,2.3$ \\
  & Abacus & $1.1\,/\,0.9$ & $2.7\,/\,2.5$ & $276\,/\,393$ & $2.3\,/\,2.2$ & $48.1\,/\,41.9$ ($1.7\,/\,1.2$) & $0.9\,/\,0.6$ & $0.9\,/\,0.6$ \\
  & Planck $\Lambda$CDM & $0.7\,/\,0.5$ & $2.4\,/\,2.3$ & $471\,/\,593$ & $0.8\,/\,0.8$ & $35.5\,/\,30.8$ ($0.7\,/\,0.4$) & $0.7\,/\,0.5$ & $0.5\,/\,0.3$ \\
  & Free $\Lambda$CDM (all) & $0.6\,/\,0.4$ & $2.3\,/\,2.2$ & $534\,/\,664$ & $0.4\,/\,0.3$ & $34.4\,/\,29.9$ ($0.6\,/\,0.3$) & $0.8\,/\,0.5$ & $0.5\,/\,0.3$ \\
  & Free $\Lambda$CDM (low-$z$) & $0.7\,/\,0.5$ & $2.4\,/\,2.2$ & $514\,/\,639$ & $0.4\,/\,0.4$ & $34.8\,/\,30.3$ ($0.6\,/\,0.3$) & $0.8\,/\,0.5$ & $0.5\,/\,0.3$ \\
\bottomrule
\end{tabular}
\caption{As Table~\ref{tab:bump_main}, for LRG1 alone.}
\label{tab:bump_LRG1}
\end{table*}

\begin{table*}
\centering
\small
\setlength{\tabcolsep}{4pt}
\begin{tabular}{llccccccc}
\toprule
  & Reference & $Z$ global & $Z$ local & mocks $\geq$ data & $Z_3$ & $\chi^2$ ($\sigma$) & sliding $\chi^2$ & sliding $\Delta\chi^2$ \\
  & & [$\sigma$] & [$\sigma$] & & [$\sigma$, local] & & [$\sigma$, global] & [$\sigma$, global] \\
\midrule
  \multicolumn{9}{l}{\textbf{NGC\,+\,SGC}} \\
  & EZmocks & $2.7\,/\,2.4$ & $3.9\,/\,3.6$ & $1\,/\,8$ & $3.7\,/\,3.5$ & $61.9\,/\,53.8$ ($2.8\,/\,2.2$) & $2.4\,/\,2.1$ & $1.8\,/\,1.5$ \\
  & Abacus & $3.5\,/\,3.1$ & $4.5\,/\,4.2$ & $0\,/\,0$ & $4.3\,/\,4.0$ & $56.9\,/\,49.5$ ($2.4\,/\,1.8$) & $2.9\,/\,2.5$ & $1.1\,/\,0.8$ \\
  & Planck $\Lambda$CDM & $1.7\,/\,1.4$ & $3.2\,/\,3.0$ & $66\,/\,139$ & $2.6\,/\,2.4$ & $47.9\,/\,41.6$ ($1.7\,/\,1.2$) & $1.6\,/\,1.3$ & $1.7\,/\,1.4$ \\
  & Free $\Lambda$CDM (all) & $1.0\,/\,0.8$ & $2.6\,/\,2.5$ & $304\,/\,446$ & $1.8\,/\,1.7$ & $39.1\,/\,34.0$ ($1.0\,/\,0.6$) & $1.0\,/\,0.8$ & $1.7\,/\,1.4$ \\
  & Free $\Lambda$CDM (low-$z$) & $0.8\,/\,0.6$ & $2.5\,/\,2.3$ & $407\,/\,558$ & $1.5\,/\,1.4$ & $36.4\,/\,31.7$ ($0.8\,/\,0.4$) & $0.8\,/\,0.6$ & $1.5\,/\,1.3$ \\
  \midrule
  \multicolumn{9}{l}{\textbf{NGC}} \\
  & EZmocks & $3.2\,/\,2.8$ & $4.3\,/\,4.0$ & $1\,/\,4$ & $4.1\,/\,3.8$ & $67.6\,/\,58.7$ ($3.3\,/\,2.6$) & $3.1\,/\,2.7$ & $2.5\,/\,2.0$ \\
  & Abacus & $3.8\,/\,3.4$ & $4.8\,/\,4.5$ & $0\,/\,0$ & $4.5\,/\,4.2$ & $58.3\,/\,50.7$ ($2.6\,/\,1.9$) & $3.3\,/\,2.9$ & $2.0\,/\,1.6$ \\
  & Planck $\Lambda$CDM & $2.3\,/\,2.0$ & $3.6\,/\,3.4$ & $17\,/\,46$ & $3.4\,/\,3.2$ & $52.1\,/\,45.3$ ($2.0\,/\,1.5$) & $2.4\,/\,2.0$ & $1.4\,/\,1.0$ \\
  & Free $\Lambda$CDM (all) & $1.5\,/\,1.2$ & $3.0\,/\,2.8$ & $131\,/\,222$ & $2.7\,/\,2.6$ & $43.7\,/\,38.0$ ($1.4\,/\,0.9$) & $1.5\,/\,1.2$ & $0.6\,/\,0.4$ \\
  & Free $\Lambda$CDM (low-$z$) & $0.9\,/\,0.6$ & $2.5\,/\,2.4$ & $412\,/\,538$ & $2.2\,/\,2.0$ & $38.3\,/\,33.3$ ($0.9\,/\,0.5$) & $0.9\,/\,0.6$ & $0.5\,/\,0.3$ \\
  \midrule
  \multicolumn{9}{l}{\textbf{SGC}} \\
  & EZmocks & $0.1\,/\,0.1$ & $1.9\,/\,1.7$ & $888\,/\,941$ & $1.0\,/\,0.9$ & $26.3\,/\,22.9$ ($0.1\,/\,0.1$) & $0.6\,/\,0.3$ & $0.4\,/\,0.2$ \\
  & Abacus & $1.2\,/\,0.9$ & $2.8\,/\,2.6$ & $233\,/\,351$ & $1.4\,/\,1.3$ & $32.8\,/\,28.6$ ($0.5\,/\,0.2$) & $1.0\,/\,0.7$ & $0.2\,/\,0.1$ \\
  & Planck $\Lambda$CDM & $0.0\,/\,0.0$ & $1.7\,/\,1.6$ & $953\,/\,983$ & $0.1\,/\,0.1$ & $23.1\,/\,20.1$ ($0.1\,/\,0.0$) & $0.5\,/\,0.3$ & $0.4\,/\,0.3$ \\
  & Free $\Lambda$CDM (all) & $0.0\,/\,0.0$ & $1.7\,/\,1.6$ & $954\,/\,983$ & $-0.3\,/\,-0.3$ & $22.8\,/\,19.8$ ($0.1\,/\,0.0$) & $0.5\,/\,0.3$ & $0.4\,/\,0.3$ \\
  & Free $\Lambda$CDM (low-$z$) & $0.1\,/\,0.1$ & $1.9\,/\,1.7$ & $888\,/\,941$ & $-0.2\,/\,-0.2$ & $21.8\,/\,18.9$ ($0.0\,/\,0.0$) & $0.4\,/\,0.2$ & $0.3\,/\,0.2$ \\
\bottomrule
\end{tabular}
\caption{As Table~\ref{tab:bump_main}, for LRG2 alone.}
\label{tab:bump_LRG2}
\end{table*}

\section{Is the excess in BOSS, and cross correlation, data as well?}
\label{sec:BOSS}
\begin{figure*}
    \centering
    \includegraphics[width=\textwidth]{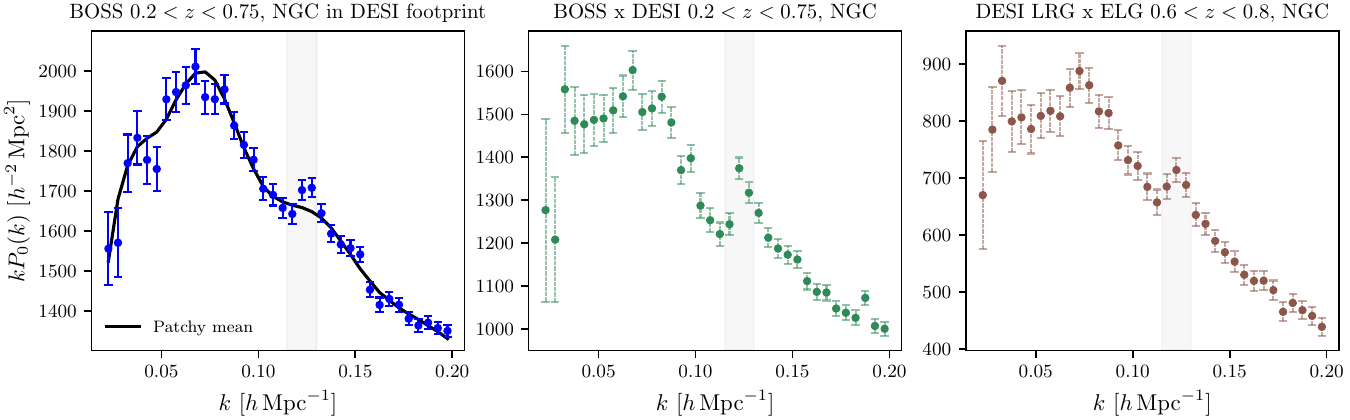}
    \caption{\emph{Left panel}: BOSS DR12 power spectrum monopole for a wide redshift bin $0.2<z<0.75$ restricting this to DESI DR1 footprint in NGC as described in the text. \emph{Central panel}: cross correlation of DESI and BOSS overdensity fields in the range $0.2<z<0.75$, where common tracers (identified via their angular position) have been vetoed. Errorbars, provided just as a reference, have been estimated with a window-convolved Gaussian covariance.
    \emph{Right panel}: internal DESI cross correlation between LRGs and ELGs sample in the  redshift range $0.6<z<0.8$.}
    \label{fig:bossNcross}
\end{figure*}

BOSS DR12 data~\cite{BOSS:2016wmc} overlap with DESI at the redshifts and in the patch of the sky of the excess reported in this paper. Under the assumption that there are no common systematics between the two datasets, a significant feature in the cross-correlation between DESI and BOSS would point towards an interpretation in terms of a large statistical fluctuation. Unfortunately, no mock catalogs with both BOSS and DESI galaxies are publicly available, which makes the estimate of the covariance delicate, and as such we refrain from quoting any significance of the excess.
In our preliminary estimate, we take the full BOSS DR12 NGC catalog and attempt  a measurement of the excess in the DESI DR1 footprint, as well as in cross-correlation with DESI low-$z$ samples. Notice that the BOSS DR12 selection changes significantly with redshift \cite{BOSS:2016apd}. We make use of the data catalog \texttt{CMASSLOWZTOT} NGC treating it as a single redshift bin spanning $0.2<z<0.75$, weighting tracers with the combination \texttt{WEIGHT\_SYSTOT}$\times($\texttt{WEIGHT\_CP} +  \texttt{WEIGHT\_NOZ}$ -1) \times  $\texttt{WEIGHT\_FKP} \cite{BOSS:2015ewx}.  The power spectrum monopole is then measured with the same \texttt{pypower} estimator as the DESI results, while not performing the $\theta$-cut, both for the data and the Patchy mocks \cite{Kitaura:2015uqa}.
We use the latter to estimate the BOSS auto-covariance and build a reference mean. 

As reported in the left panel of Fig.~\ref{fig:bossNcross}, measuring the clustering of BOSS galaxies in the DESI footprint returns a pattern similar, at least qualitatively, to the one observed in the low-$z$ DESI tracers. That is, the central $k$-bin of the gray band has a positive fluctuation compared to the Patchy mocks mean (which may itself differ from a best-fit prediction obtained when varying both cosmological and bias parameters).
To some extent, the excess reported here and in the main text could be connected to the mild preferences for primordial features around the BAO scale in \cite{Ballardini:2026onp} and \cite{Chen:2026gxp}.

We further attempt, as we have both catalogs at our disposal, to check the cross correlation between the two aforementioned datasets. Several complications, however, bare us from a robust assessment, for instance the lack of mocks to compute the datavector covariance. We thus caution that this attempt is just an exploratory direction aimed at better understanding the feature highlighted in the main sections. We estimated the cross-spectrum taking DESI low-$z$ as one single field, that is joining the BGS at $0.2<z<0.4$ with LRGs at $0.4<z<0.75$. Then any BOSS galaxy within $1\,\mathrm{arcsec}$ of a DESI galaxy was dropped, obtaining two fully disjoint samples with no shot-noise contribution. We do not apply the same to the randoms, such that the amplitude of this measurement does not necessarily reflect the one in the true cross-power spectrum. In the central panel of Fig.~\ref{fig:bossNcross}, we report the cross-spectrum, with errorbars derived from an analytic Gaussian covariance \cite{Li:2018scc} (after checking that this prescription was reproducing at the $10\%$ level the numerical auto-spectra ones). The eye test indicates a similar pattern as the one observed in the two auto-spectra of BOSS and DESI. 
As another type of cross-correlation, the right panel of Fig.~\ref{fig:bossNcross} shows the cross-spectrum of LRGs and ELGs samples in the LRG2 redshift range, where the errorbars have been estimated again with an analytical covariance. 
Again, a excess around $k \sim 0.12 \, \Mpc$ can be guessed in the LRG2$\times$ELG cross-power spectrum monopole. 
Bearing all mentioned caveats, these additional tests, at face value, reinforce the indication that the excess may be due to an unusually large fluctuation. 

\section{Correlated fluctuations at smaller scales}
\label{sec:Pslash}
\begin{figure}
    \includegraphics[width = 0.85\columnwidth]{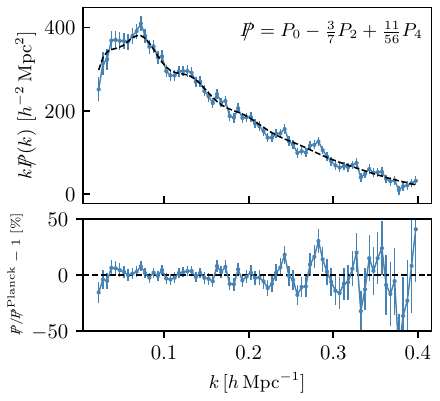}
    \label{fig:ELG2-Pslash}
    \caption{ELG2 power spectrum combination $\slashed{P}$ of the three multipoles $\ell=0,\,2,\,4$ that is least sensitive to non-linearities in redshift-space distortions at one-loop order \cite{DAmico:2021ymi}, compared to its best EFT fit. Despite the visual impact, the correlated residuals at $k>0.2\,h\mathrm{Mpc}^{-1}$ have a negligible significance of $p\approx0.37$. 
    For reference, the global $p$-value of the fit is about $0.63 \, (0.89)$ for  $k<0.4 \, (0.2) \, h\mathrm{Mpc}^{-1}$. 
    }
\end{figure}

One of the original motivation for this work was the hope to extend the DESI benchmark analysis beyond $k_{\rm max} = 0.2\,\Mpc$ in combinations of the power spectrum multipoles where LOS-dependence contributions are tamed, similarly to what has been done with SDSS/BOSS data \cite{DAmico:2021ymi,Ivanov:2021fbu}. This is motivated by the large improvements we expect in the constraining power on new physics scenarios, see for example \cite{Verdiani:2025jcf}. We stress that the DESI collaboration recommends stopping at $k_{\rm max} = 0.2\,\Mpc$, as the importance of systematic effects, \emph{e.g.} fiber collisions, has not been assessed beyond this scale. 
Our exploratory approach is to take the $\slashed{P}$ statistics of Ref.~\cite{DAmico:2021ymi}, which suppresses non-linear redshift-space distortions, and fit a theoretical best-fit model all the way to $k_{\rm max} = 0.4\,\Mpc$. In doing so we notice what, at least to an eye test, looks like a coherent pattern of oscillations beyond $k = 0.2\,\Mpc$. This feature is present in several tracers but it is larger for ELG2, whose power spectrum is shown in Fig.~\ref{fig:ELG2-Pslash}.  So far, our attempts to clarify the origin of this oscillatory feature or to model it without substantially weakening the cosmological constraints have not been successful.

\bibliography{DESI_refs}

\end{document}